\documentclass{article}
\usepackage{spconf}
\usepackage{amsmath,amssymb}
\usepackage{graphicx}
\usepackage{kotex}
\usepackage{booktabs}
\usepackage{multirow}
\usepackage{makecell}
\usepackage{array}
\usepackage[table]{xcolor}
\usepackage{pifont}
\usepackage{arydshln}

\usepackage{hyperref}

\newcommand{\cmark}{\textcolor{green!50!black}{\ding{51}}}
\newcommand{\xmark}{\textcolor{red!70!black}{\ding{55}}}

\title{Flow-Based Target Speaker Extraction with Positive and Negative Enrollments}

\name{GaRam Lee$^{*}$, Jiseong Woo$^{*}$, Jaehyun Ahn, Heeseung Kim$^{\dagger}$\thanks{* Co-first Authors, $\dagger$ Corresponding Author.}}
\address{Department of AI, University of Seoul, Seoul, South Korea}

\begin{document}
\maketitle
\begin{abstract}
Target speaker extraction (TSE) typically assumes a clean target-only enrollment, which is difficult to obtain in noisy multi-speaker environments. Recent work uses Positive and Negative (PN) Enrollments that differ in whether the target speaker is present, but has focused on discriminative approaches. Generative approaches have recently shown strong performance in conventional TSE, yet remain unexplored in this setting. We propose the first flow-based TSE framework for PN Enrollments that performs one-step inference using an estimated mixing ratio (MR). We introduce MR-Jitter for robustness to MR estimation errors, Dual Data-Space Optimization (DualDSO) for endpoint and trajectory supervision, and Distribution-Skewed Speaker Sampling (DSSS) to increase repeated speaker exposure while preserving speaker diversity. Across four mixture/enrollment conditions, our framework improves SI-SNRi by 2.32 to 2.41 dB over the P/N baseline, with consistent gains in STOI and DNSMOS.\footnote{Audio samples: \url{https://flow-pntse.github.io/}.}

\end{abstract}
\begin{keywords}
target speaker extraction, positive-negative enrollment, generative modeling, flow matching
\end{keywords}

\section{Introduction}
\label{sec:Introduction}

Target speaker extraction (TSE) aims to recover the speech of a target speaker
from a mixture containing interfering speakers and background noise. Most
existing TSE approaches are discriminative, using an enrollment utterance to
identify the target speaker and estimating the corresponding speech or a
time-frequency mask from the mixture~\cite{8736286, wang19h_interspeech}.
However, direct estimation can become difficult when the target signal is
severely corrupted by overlapping speakers or background interference, and
separation errors may also suppress target components and degrade the
reconstructed speech.

Recent generative approaches provide an alternative by modeling a clean
target-speech distribution~\cite{navon25_interspeech, kamo23_interspeech}.
Diffusion-based methods refine the target speech through iterative sampling,
typically requiring multiple inference steps~\cite{kamo23_interspeech}.
Flow-matching-based approaches provide a more direct trajectory
~\cite{navon25_interspeech}, and recent one-step flow methods have improved
inference efficiency and have been adopted for
TSE~\cite{11462446, shimizu2025meanflowtseonestepgenerativetarget}.

Another challenge in TSE is how target-speaker information is obtained. 
Most enrollment-based approaches assume access to a clean
target-only utterance, which can be difficult to obtain in practice when recordings contain multiple speakers and
background noise~\cite{xu2025target}. Instead of assuming such a clean reference, Positive and Negative (PN) Enrollments
use two noisy multi-speaker recordings: the Positive
Enrollment contains the target with interference, 
whereas the Negative Enrollment contains interference without the target. Contrasting the
two provides target identification without requiring a clean
single-speaker reference~\cite{xu2025target}. However, existing TSE methods for
Positive and Negative Enrollments remain discriminative, and generative TSE
has not yet been explored in this setting. We therefore extend one-step
flow-based generative TSE to PN Enrollments.

\begin{figure*}[t]
    \centering
    \includegraphics[width=0.99\textwidth]{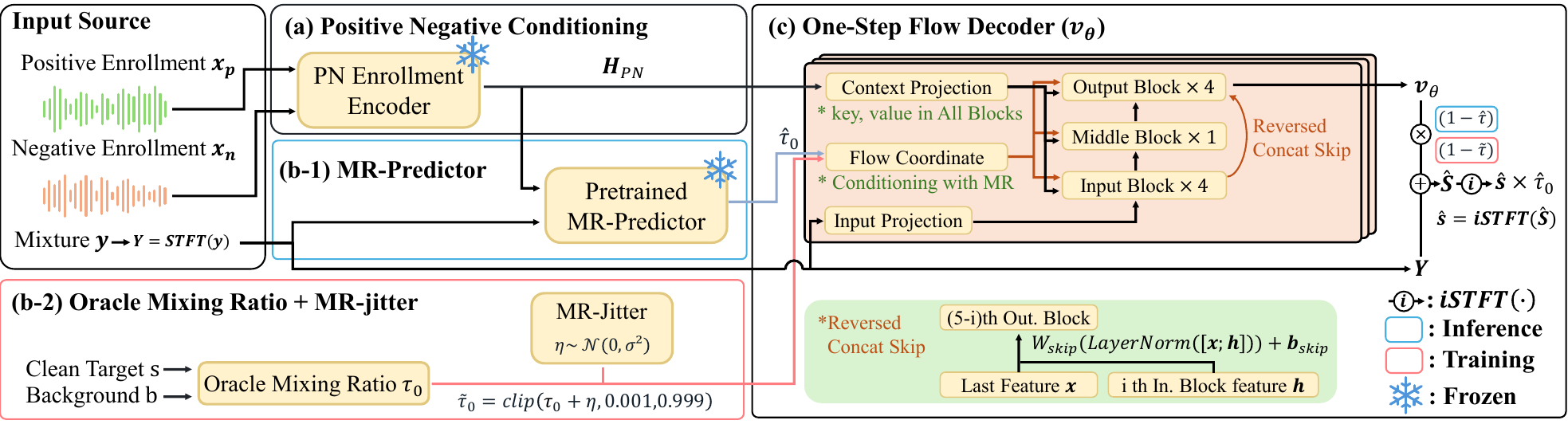}
    \caption{An overview of the proposed one-step flow framework conditioned on
    Positive and Negative Enrollments with MR-Jitter.}
    \vspace{-13pt}
    \label{fig:architecture}
\end{figure*}

Following AD-FlowTSE~\cite{11462446}, we define a background-to-target flow trajectory where the mixture position is determined by the mixing ratio (MR), estimated from the enrollments and mixture. Extending one-step generative TSE to Positive and Negative Enrollments raises two challenges. First, reliable one-step reconstruction requires robustness to MR errors and accurate finite flow updates. We address these with MR-Jitter, which perturbs the MR coordinate during training, and Dual Data-Space Optimization (DualDSO), which directly supervises endpoint and intermediate states. Second, Positive and Negative conditioning must identify the target from relationships among multiple speakers, while uniform sampling provides limited recurrence of such relationships. We therefore propose Distribution-Skewed Speaker Sampling (DSSS), which increases speaker recurrence across target and interferer roles while preserving diversity. Across four mixture/enrollment conditions, our framework yields 2.3--2.4~dB SI-SNRi gains over the baseline~\cite{xu2025target}, with consistent improvements in STOI and DNSMOS. Ablations verify the contributions of all three components.
\section{Method}
\label{sec:method}

\subsection{Positive and Negative Enrollment Conditioning}
\label{ssec:posneg_conditioning}

Let $y$ denote the mixture waveform, and let $x_p$ and $x_n$ denote the
Positive and Negative (PN) Enrollment signals~\cite{xu2025target}. $x_p$ contains
the target speaker together with interfering speech and background noise,
whereas $x_n$ contains interfering speech and background noise without the
target speaker. Comparing the two enrollments enables target speaker
identification without requiring a clean target-only reference.

The enrollments are processed by a pretrained Siamese TFGridNet
encoder~\cite{10094992}, producing dense time-frequency representations
$E_{\mathrm{pos}}$ and $E_{\mathrm{neg}}$. In the Encoder Fusion
Module~\cite{xu2025target}, learnable segment embeddings are added before
temporal concatenation and two full-band self-attention layers. The output is
truncated to the Positive Enrollment portion, yielding the fused representation
$E_{\mathrm{fused}}$. The Siamese encoder and Encoder Fusion Module are kept
frozen. A trainable linear adapter and positional embedding transform
$E_{\mathrm{fused}}$ into the decoder conditioning sequence
$\mathbf{H}_{\mathrm{PN}}$.

\subsection{One-Step Flow Decoder}
\label{ssec:flow_decoder}

Flow matching~\cite{lipman2023flow} learns a velocity field that transports
samples along a continuous path between initial and target distributions.
Following AD-FlowTSE~\cite{11462446}, we
model the observed mixture as an intermediate point on a deterministic
background-to-target trajectory parameterized by $\tau\in[0,1]$, where the
mixture lies at $\tau_0$, the oracle mixing ratio (MR) defined below. Our decoder operates
directly from this mixture state toward clean target speech using a single
Number of Function Evaluations (NFE). Let $s$ and $b$ denote the target and
background waveforms, respectively, with $y=s+b$. The oracle MR is defined as
\begin{equation}
\tau_0 =
\frac{\operatorname{RMS}(s)}
{\operatorname{RMS}(s)+\operatorname{RMS}(b)}.
\label{eq:mixing_ratio}
\end{equation}
where $\operatorname{RMS}(\cdot)$ denotes the root mean square. Here,
$\tau_0$ is the mixture position along the background-to-target trajectory.
We rescale the waveforms as $\tilde{s}=s/\tau_0$ and
$\tilde{b}=b/(1-\tau_0)$ so that the mixture lies exactly on this linear path.
Defining
$\mathbf{S}=\operatorname{STFT}(\tilde{s})$,
$\mathbf{B}=\operatorname{STFT}(\tilde{b})$, and
$\mathbf{Y}=\operatorname{STFT}(y)$, the linearity of the STFT gives 
\begin{equation}
\mathbf{Y} =
(1-\tau_0)\mathbf{B}
+
\tau_0\mathbf{S}.
\label{eq:mixture_position}
\end{equation}
The background-to-target flow path is defined as
\begin{equation}
\mathbf{X}_{\tau} =
(1-\tau)\mathbf{B}
+
\tau\mathbf{S},
\qquad
\tau\in[0,1].
\label{eq:flow_path}
\end{equation}
The corresponding target vector field is
$\mathbf{u}_{\tau}=\mathbf{S}-\mathbf{B}$. Thus,
$\mathbf{Y}=\mathbf{X}_{\tau_0}$ and $\mathbf{S}$ is the target endpoint at
$\tau=1$.

The velocity estimator follows the UDiT architecture used in
AD-FlowTSE~\cite{11462446} and receives $\mathbf{H}_{\mathrm{PN}}$ through
cross-attention. We denote its finite-interval velocity estimate by
$v_{\theta}(\mathbf{X},\mathbf{H}_{\mathrm{PN}},\tau_a,\tau_b)$, where
$\tau_a$ and $\tau_b$ are the starting and ending flow coordinates,
respectively. For the mixture-to-target transition, $\tau_a=\tau_0$ and
$\tau_b=1$, giving
\begin{equation}
\widehat{\mathbf{v}} =
v_{\theta}
\left(
\mathbf{Y},
\mathbf{H}_{\mathrm{PN}},
\tau_0,
1
\right).
\label{eq:velocity_estimate}
\end{equation}

At inference, a separately pretrained MR Predictor estimates $\hat{\tau}_0$
by combining ECAPA-TDNN~\cite{desplanques20_interspeech} speaker features of
the mixture waveform with the frozen enrollment representation
$E_{\mathrm{fused}}$. This allows the predictor to exploit both mixture
information and target-speaker information inferred from the PN Enrollments. The MR Predictor remains frozen during decoder training.
Using $\hat{\tau}_0$, the rescaled target spectrum is reconstructed with a
single NFE:
\begin{equation}
\widehat{\mathbf{S}} =
\mathbf{Y}
+
(1-\hat{\tau}_0)
v_{\theta}
\left(
\mathbf{Y},
\mathbf{H}_{\mathrm{PN}},
\hat{\tau}_0,
1
\right).
\label{eq:one_step_inference}
\end{equation}
Here, $1-\hat{\tau}_0$ is the remaining interval from the mixture position to
the target endpoint. Since $\widehat{\mathbf{S}}$ represents the rescaled
target spectrum, we apply the inverse STFT and multiply the reconstructed
waveform by $\hat{\tau}_0$ to recover the target waveform at its original
scale. Thus, the estimated MR affects both the one-step flow coordinate and
the final waveform rescaling.

\subsubsection{MR-Jitter}
\label{sssec:mr_jitter}

During training, the decoder uses the oracle mixture coordinate $\tau_0$, whereas one-step inference relies on its estimate $\hat{\tau}_0$. 
Since the estimated MR determines both the starting coordinate and the remaining update length, estimation errors directly affect one-step reconstruction. 

This issue is particularly relevant with PN Enrollments, where target information for MR prediction must be inferred from noisy multi-speaker enrollments. We therefore introduce MR-Jitter, which perturbs $\tau_0$ during training:
\begin{equation}
\widetilde{\tau}_0 =
\operatorname{clip}
\left(
\tau_0+\eta,
10^{-3},
1-10^{-3}
\right),
\qquad
\eta\sim\mathcal{N}(0,\sigma^2).
\label{eq:mr_jitter}
\end{equation}

MR-Jitter changes only the coordinate provided to the decoder while keeping
the mixture $\mathbf{Y}$ fixed. Since the update length becomes
$1-\widetilde{\tau}_0$, the target velocity is adjusted as
$\mathbf{u}_{\mathrm{tar}}
=(\mathbf{S}-\mathbf{Y})/(1-\widetilde{\tau}_0)$.
The decoder predicts
$\widehat{\mathbf{v}}
=v_{\theta}(\mathbf{Y},\mathbf{H}_{\mathrm{PN}},
\widetilde{\tau}_0,1)$,
so that the update targets the same endpoint $\mathbf{S}$ under the perturbed
coordinate. When $\widetilde{\tau}_0=\tau_0$,
$\mathbf{u}_{\mathrm{tar}}=\mathbf{S}-\mathbf{B}$, recovering the original
target vector field.

\subsubsection{Dual Data-Space Optimization}
\label{sssec:dualdso}

Beyond robustness to MR estimation errors, reliable one-step reconstruction also requires the finite update itself to reach the target accurately. The standard velocity objective supervises the predicted velocity rather than the state reached after this update. Adapting the Data-Space Optimization (DSO) principle of MeCo~\cite{meco2026}, we introduce DualDSO to directly supervise finite updates in data space for both the mixture-to-target transition and sampled intermediate flow intervals.

Using the jittered coordinate, we define the endpoint term as
\begin{equation}
\mathbf{e}_{\mathrm{end}}
=
\mathbf{Y}
+
(1-\widetilde{\tau}_0)
v_{\theta}
\left(
\mathbf{Y},
\mathbf{H}_{\mathrm{PN}},
\widetilde{\tau}_0,
1
\right)
-
\mathbf{S}.
\label{eq:dso_endpoint_error}
\end{equation}
This measures the one-step landing error from the jittered coordinate. For the $i$-th example, we define $q_{\mathrm{end}}^{(i)}=\frac{1}{CT}\|\mathbf{e}_{\mathrm{end}}^{(i)}\|_2^2$, where $\|\cdot\|_2$ denotes the $\ell_2$ norm over the $CT$ elements. Following the error-dependent weighting used in MeanFlow-TSE~\cite{shimizu2025meanflowtseonestepgenerativetarget}, the endpoint objective is
\begin{equation}
\mathcal{L}_{\mathrm{end}}
=
\frac{1}{N}
\sum_{i=1}^{N}
\operatorname{sg}
\left(
\frac{1}{q_{\mathrm{end}}^{(i)}+c_0}
\right)
q_{\mathrm{end}}^{(i)},
\qquad
c_0=10^{-3},
\label{eq:dso_endpoint_loss}
\end{equation}
where $N$ is the batch size and $\operatorname{sg}(\cdot)$ denotes stop-gradient. This endpoint term directly supervises the mixture-to-target update used for one-step inference, but constrains only this transition. We therefore additionally supervise sampled intermediate intervals to regularize the same finite-update rule throughout the flow trajectory.

Specifically, we sample $z_1,z_2\sim\mathcal{N}(-0.4,1)$, apply the sigmoid function, and set $\tau_a$ and $\tau_b$ to the smaller and larger values, respectively. The trajectory error is
\begin{equation}
\mathbf{e}_{\mathrm{traj}}
=
\mathbf{X}_{\tau_a}
+
(\tau_b-\tau_a)
v_{\theta}
\left(
\mathbf{X}_{\tau_a},
\mathbf{H}_{\mathrm{PN}},
\tau_a,
\tau_b
\right)
-
\mathbf{X}_{\tau_b}.
\label{eq:dso_trajectory_error}
\end{equation}
We define $q_{\mathrm{traj}}^{(i)}=\frac{1}{CT}\|\mathbf{e}_{\mathrm{traj}}^{(i)}\|_2^2$ and $\mathcal{L}_{\mathrm{traj}}=\frac{1}{N}\sum_{i=1}^{N}q_{\mathrm{traj}}^{(i)}$. The endpoint term optimizes the inference transition, while the trajectory term regularizes the same finite-update rule over sampled flow intervals. The final objective is $\mathcal{L}_{\mathrm{DualDSO}}=\mathcal{L}_{\mathrm{end}}+\mathcal{L}_{\mathrm{traj}}$. Adaptive weighting is applied only to $\mathcal{L}_{\mathrm{end}}$, while $\mathcal{L}_{\mathrm{traj}}$ uses the normalized squared $\ell_2$ error.

\subsection{Distribution-Skewed Speaker Sampling}
\label{ssec:DSSS}

PN conditioning identifies the target from relationships among multiple speakers in noisy enrollments. With uniform sampling from a large speaker pool, however, most speaker configurations are rarely revisited, limiting repeated learning of these relationships. We therefore propose Distribution-Skewed Speaker Sampling (DSSS), which partitions the training speakers into fixed smaller and larger subsets and, for each training sample, selects either subset with probability $0.5$ for sampling all target, interferer, and enrollment speakers. This skewed sampling makes speakers in the smaller subset recur more frequently across different roles while the larger subset preserves diversity, without relying on the difficulty ranking used in curriculum learning~\cite{liu24j_interspeech}.

\begin{table*}[t]
\centering
\caption{
TSE comparison across four speaker conditions.
Values are mean (95\% CI), with $N=5{,}000$ per condition;
DNS = DNSMOS-OVRL.
Best results per metric and condition are shown in bold.
$\dagger$ Results are from the original paper, with reported standard deviations converted to 95\% CI.
}
\label{tab:main_results}
\small
\renewcommand{\arraystretch}{1.03}
\setlength{\tabcolsep}{3.2pt}
\newcommand{\ci}[2]{#1(#2)}
\begin{tabular*}{0.90\textwidth}{
@{\extracolsep{\fill}}
llcccc
@{}
}
\toprule
\multirow{2}{*}[-0.45ex]{\textbf{Method}}
&
\multirow{2}{*}[-0.45ex]{\textbf{Metric}}
&
\multicolumn{2}{c}{\textbf{2 Speakers in Mixture}}
&
\multicolumn{2}{c}{\textbf{3 Speakers in Mixture}}
\\
\cmidrule(lr){3-4}
\cmidrule(l){5-6}
&
&
\textbf{2 Spks in Enroll}
&
\textbf{3 Spks in Enroll}
&
\textbf{2 Spks in Enroll}
&
\textbf{3 Spks in Enroll}
\\
\midrule

\multirow{5}{*}{TCE~\cite{chen24d_interspeech}$^{\dagger}$}
&
SNRi
& \ci{8.48}{.06}
& \ci{7.84}{.07}
& \ci{8.47}{.07}
& \ci{8.57}{.06}
\\
&
SI-SNRi
& \ci{6.67}{.10}
& \ci{5.57}{.12}
& \ci{6.63}{.10}
& \ci{5.13}{.11}
\\
&
PESQ
& \ci{1.91}{.01}
& \ci{1.80}{.01}
& \textbf{\ci{1.91}{.01}}
& \ci{1.53}{.01}
\\
&
STOI
& \ci{0.682}{.003}
& \ci{0.650}{.004}
& \ci{0.682}{.003}
& \ci{0.551}{.004}
\\
&
DNS
& \ci{1.85}{.01}
& \ci{1.84}{.01}
& \ci{1.85}{.01}
& \ci{1.65}{.01}
\\
\midrule

\multirow{5}{*}{Xu et al.~\cite{xu2025target}$^{\dagger}$}
&
SNRi
& \textbf{\ci{10.14}{.07}}
& \textbf{\ci{9.93}{.08}}
& \ci{10.42}{.07}
& \ci{10.37}{.07}
\\
&
SI-SNRi
& \ci{8.85}{.10}
& \ci{8.54}{.11}
& \ci{8.42}{.10}
& \ci{8.29}{.11}
\\
&
PESQ
& \textbf{\ci{2.07}{.01}}
& \textbf{\ci{2.06}{.01}}
& \ci{1.79}{.01}
& \textbf{\ci{1.78}{.01}}
\\
&
STOI
& \ci{0.758}{.003}
& \ci{0.749}{.003}
& \ci{0.668}{.003}
& \ci{0.665}{.004}
\\
&
DNS
& \ci{2.14}{.01}
& \ci{2.13}{.01}
& \ci{1.93}{.01}
& \ci{1.92}{.01}
\\
\midrule

\multirow{5}{*}{Ours}
&
SNRi
& \ci{9.49}{.08}
& \ci{9.28}{.08}
& \textbf{\ci{11.48}{.07}}
& \textbf{\ci{11.37}{.07}}
\\
&
SI-SNRi
& \textbf{\ci{11.25}{.12}}
& \textbf{\ci{10.95}{.13}}
& \textbf{\ci{10.80}{.13}}
& \textbf{\ci{10.61}{.14}}
\\
&
PESQ
& \ci{2.05}{.01}
& \ci{2.03}{.01}
& \ci{1.79}{.01}
& \textbf{\ci{1.78}{.01}}
\\
&
STOI
& \textbf{\ci{0.836}{.003}}
& \textbf{\ci{0.829}{.003}}
& \textbf{\ci{0.778}{.003}}
& \textbf{\ci{0.772}{.003}}
\\
&
DNS
& \textbf{\ci{2.47}{.01}}
& \textbf{\ci{2.45}{.01}}
& \textbf{\ci{2.25}{.01}}
& \textbf{\ci{2.23}{.01}}
\\
\bottomrule
\end{tabular*}
\vspace{-13pt}
\end{table*}
\begin{table}[t]
\centering

\caption{
Ablation studies on MR-Jitter, DualDSO, and DSSS under the
3/3 speaker condition. Mean (95\% CI), $N=5{,}000$.
DNS denotes DNSMOS-OVRL.
}
\label{tab:ablation}

\small
\renewcommand{\arraystretch}{1.0}

\newcommand{\ci}[2]{#1(#2)}

\setlength{\tabcolsep}{0pt}

\begin{tabular*}{\columnwidth}{
@{\extracolsep{\fill}}
lccccc
@{}
}
\toprule

\textbf{Value}
& \textbf{SNRi}
& \textbf{SI-SNRi}
& \textbf{PESQ}
& \textbf{STOI}
& \textbf{DNS} \\

\midrule

\rowcolor{gray!15}
\multicolumn{6}{@{}l@{}}{
    \textit{MR-Jitter $\sigma$ (DSSS ratio: 200:721, DualDSO: \textcolor{green!50!black}{\cmark})}
} \\

\rowcolor{white}
0
& \ci{8.94}{.10}
& \ci{5.32}{.20}
& \ci{1.48}{.01}
& \ci{0.659}{.004}
& \ci{1.83}{.01} \\

\textbf{0.25}
& \textbf{\ci{11.37}{.07}}
& \textbf{\ci{10.61}{.14}}
& \textbf{\ci{1.78}{.01}}
& \textbf{\ci{0.772}{.003}}
& \textbf{\ci{2.23}{.01}} \\

0.5
& \ci{11.27}{.07}
& \ci{10.47}{.14}
& \ci{1.76}{.01}
& \ci{0.769}{.003}
& \ci{2.20}{.01} \\

\cdashline{1-6}[0.3pt/1.5pt]

\rowcolor{gray!15}
\multicolumn{6}{@{}l@{}}{
    \textit{DualDSO (MR-Jitter: $\sigma=0.25$, DSSS ratio: 200:721)}
} \\

\rowcolor{white}
\xmark
& \ci{11.17}{.07}
& \ci{10.33}{.14}
& \ci{1.74}{.01}
& \ci{0.763}{.003}
& \ci{2.17}{.01} \\

\textcolor{green!50!black}{\cmark}
& \textbf{\ci{11.37}{.07}}
& \textbf{\ci{10.61}{.14}}
& \textbf{\ci{1.78}{.01}}
& \textbf{\ci{0.772}{.003}}
& \textbf{\ci{2.23}{.01}} \\

\cdashline{1-6}[0.3pt/1.5pt]

\rowcolor{gray!15}
\multicolumn{6}{@{}l@{}}{
    \textit{DSSS ratio (Small:Large, MR-Jitter: $\sigma=0.25$, DualDSO: \textcolor{green!50!black}{\cmark})}
} \\

\rowcolor{white}
0:921~(\xmark)
& \ci{11.26}{.07}
& \ci{10.39}{.14}
& \ci{1.75}{.01}
& \ci{0.764}{.003}
& \ci{2.18}{.01} \\

100:821
& \ci{11.19}{.08}
& \ci{10.29}{.15}
& \ci{1.76}{.01}
& \ci{0.765}{.004}
& \ci{2.20}{.01} \\

\textbf{200:721}
& \textbf{\ci{11.37}{.07}}
& \textbf{\ci{10.61}{.14}}
& \ci{1.78}{.01}
& \textbf{\ci{0.772}{.003}}
& \ci{2.23}{.01} \\

300:621
& \ci{11.35}{.08}
& \ci{10.57}{.15}
& \textbf{\ci{1.79}{.01}}
& \ci{0.771}{.004}
& \textbf{\ci{2.25}{.01}} \\

460:461
& \ci{11.30}{.07}
& \ci{10.50}{.15}
& \ci{1.78}{.01}
& \ci{0.768}{.003}
& \ci{2.20}{.01} \\

\bottomrule
\end{tabular*}
\vspace{-13pt}
\end{table}
\section{Experimental Results}
\label{sec:experimental_results}

\subsection{Experimental Setup}
\label{ssec:exp_setup}

\textbf{Data and preprocessing.}
Following~\cite{xu2025target}, we use LibriSpeech ~\cite{7178964}
\texttt{train-clean-360}, \texttt{dev-clean}, and \texttt{test-clean}
for training, validation, and test, respectively, with
WHAM! \cite{wichern19_interspeech} noise splits.
Mixture construction and enrollment formation follow~\cite{xu2025target}.
Training uses 3s mixtures and 3s Positive and Negative Enrollments.
We use a 510-point STFT with a window length of 510 and a hop length
of 128, concatenating real and imaginary components.
During training, WHAM! noise is added at an SNR uniformly sampled
from $[-3,3]$ dB.

For DSSS (Sec.~\ref{ssec:DSSS}), the 921 training speakers are partitioned
into subsets of 200 and 721 speakers. For each training example,
one subset is selected with probability $0.5$, and all speakers are sampled
from the selected subset. A speaker in the smaller subset is therefore sampled
approximately $3.61$ times more frequently than one in the
larger subset.

\textbf{Training.}
We optimize the conditioning module and UDiT decoder, while the pretrained Siamese encoder and Encoder Fusion Module remain frozen.
UDiT uses hidden size 512, 8 attention heads, and 8 layers.
We train for 150 epochs with AdamW using a learning rate of $5\times10^{-5}$, DualDSO objective, and a global batch size of 8.
The MR Predictor is trained separately following AD-FlowTSE~\cite{11462446} and remains frozen during decoder training.
MR-Jitter uses $\sigma=0.25$, and the checkpoint with the lowest validation loss is selected.

\textbf{Baselines and evaluation.}
We use the Positive and Negative Enrollment method~\cite{xu2025target}\footnote{We use the published model's official checkpoint~\cite{xu2025target}, as we could not reproduce the results of the variant later released on GitHub from scratch.} and TCE~\cite{chen24d_interspeech} as baselines, using results
reported in~\cite{xu2025target}.
Following~\cite{xu2025target}, we evaluate four mixture/enrollment
speaker-count combinations: 2/2, 2/3, 3/2, and 3/3.
In both the mixture and Positive Enrollment, the 2- and 3-speaker
conditions contain the target with one and two interferers, respectively,
whereas the Negative Enrollment contains only the corresponding
interferer(s).
Each condition contains 5,000 fixed 6s LibriSpeech
\texttt{test-clean} mixtures with 3s enrollments and WHAM! noise sampled
at $[-2.5,2.5]$ dB SNR.
The trained model is directly applied to the 6s evaluation mixtures.
We report SNRi and SI-SNRi~\cite{8683855}, PESQ~\cite{941023},
STOI~\cite{5713237}, and DNSMOS-OVRL~\cite{9746108}.

\subsection{Results}
\label{ssec:results}

\subsubsection{Model Comparison}
\label{sssec:model_comparison}

Table~\ref{tab:main_results} summarizes the comparison across the four
speaker conditions. Compared with the Positive and Negative Enrollment
baseline~\cite{xu2025target}, our model consistently improves SI-SNRi
by 2.32--2.41~dB. STOI also increases by 0.078--0.110 and DNSMOS by
0.31--0.33, while PESQ remains comparable with differences within 0.03.
For SNRi, our model is 0.65~dB lower under the two-speaker mixture
conditions, but improves the baseline by 1.06 and 1.00~dB under the
3/2 and 3/3 conditions. Compared with TCE, the proposed model achieves
higher SNRi, SI-SNRi, STOI, and DNSMOS across all four conditions,
and higher PESQ in all but the 3/2 condition.

\subsubsection{Ablation Studies}
\label{sssec:ablation}

Table~\ref{tab:ablation} presents ablation studies on MR-Jitter,
DualDSO, and DSSS under the 3/3 speaker condition.
With DualDSO and DSSS fixed, MR-Jitter improves all metrics:
SI-SNRi increases from $5.32$~dB at $\sigma=0$ to $10.47$ and
$10.61$~dB at $\sigma=0.5$ and $0.25$, respectively. 
The improvement at $\sigma=0.25$ is statistically significant compared with both $\sigma=0$ and $0.5$ ($p<0.01$).
At $\sigma=0.25$, DualDSO improves SI-SNRi from $10.33$ to
$10.61$~dB, with statistically significant improvements across all metrics ($p<0.01$).

The $200{:}721$ DSSS partition improves SI-SNRi over uniform sampling
from $10.39$ to $10.61$~dB ($p<0.01$).
The DSSS ratio ablation shows that $200{:}721$ achieves the highest
SNRi, SI-SNRi, and STOI, whereas $300{:}621$ gives slightly higher
PESQ and DNSMOS.
The results indicate complementary benefits from MR-Jitter for MR
estimation errors, DualDSO for finite-update supervision, and
DSSS for repeated speaker exposure while retaining speaker diversity.
\section{Conclusion}
\label{sec:Conclusion}

We proposed a one-step flow-based TSE framework for PN
Enrollments, extending generative TSE to this previously discriminative setting.
To support one-step reconstruction,
we introduced MR-Jitter for robustness to MR estimation errors, and DualDSO
for direct data-space supervision, together with DSSS to improve speaker-relation learning under PN conditioning.
Experiments showed consistent improvements in SI-SNRi, STOI, and DNSMOS across mixture and enrollment conditions.
Ablation studies confirmed the complementary benefits of all three components.

\section{Acknowledgments}
This work was supported by the Korea Government (MSIT) through the National Research Foundation of Korea (NRF) (No. RS-2022-NR068754, No. RS-2026-25601142) and by the supercomputing resources provided by the Urban Big Data and AI Institute of the University of Seoul (\url{http://ubai.uos.ac.kr}). We used an LLM for language refinement.

{\fontsize{9}{12}\selectfont
\bibliographystyle{IEEEbib}
\bibliography{main}
}

\end{document}